# Photon statistics of spatially structured phase-conjugated light

**Aarón A. Aguilar-Cardoso[1,*], Tobey J.B. Luck[1], Manuel F. Ferrer-Garcia[1], Cheng Li[1], Jeremy Upham[1], Jeff S. Lundeen[1,2], and Robert W. Boyd[1,3]**

[1] *Nexus for Quantum Technologies, Department of Physics, University of Ottawa, Ottawa, K1N 6N5, ON, Canada*
[2] *National Research Council of Canada, 100 Sussex Drive, Ottawa, Ontario K1A 0R6, Canada.*
[3] *Institute of Optics, University of Rochester, Rochester, 14627, NY, USA.*
[*] *aagui026@uottawa.ca*

**Stimulated parametric down-conversion offers an all-optical approach to phase conjugation through nonlinear optical interactions. To characterize the photon statistics of spatially structured phase-conjugated fields generated through this process, we develop a multimode quantum theoretical model combining the spatial decomposition of the nonlinear interaction with the quantum theory of parametric amplification. Our model shows that the phase-conjugated field is described by a multimode product of displaced thermal states, with each spatial mode characterized by a mode-dependent squeezing parameter. Experimentally, we phase conjugate Laguerre–Gaussian and angular modes and measure the mean stimulated photon number, finding good agreement with our theoretical predictions. Combining these measurements with our model, we estimate the Mandel parameter of the phase-conjugated fields, revealing a mode-dependent variation across the Laguerre–Gaussian basis, in contrast to its uniform behavior across the angular basis. These results establish spatial mode structure as a controllable degree of freedom for engineering the photon statistics of nonlinear phase-conjugated light, providing a quantum theoretical framework for understanding and designing structured-light transformations in quantum optical applications.**

## 1. INTRODUCTION

Phase conjugation (PC) is a fundamental optical process in which the phase structure of a wave is reversed. The applicability of this process has been demonstrated in a wide range of applications, including aberration correction [1], quantum imaging [2], quantum communications [3], and the generation and processing of nonclassical optical states [4]. In particular, nonlinear optical processes such as stimulated parametric down-conversion (StimPDC), in its three-wave-mixing and four-wave-mixing implementations, provide natural mechanisms for realizing PC transformations [5]. More recently, the growing interest in structured light and high-dimensional quantum information has further increased the relevance of PC, particularly as a mechanism for frequency conversion and the manipulation and transfer of spatially encoded quantum states.

Existing quantum theoretical approaches to nonlinear PC are largely divided into two disconnected frameworks. On one hand, single-mode quantum models provide a rigorous description of photon statistics, gain dynamics, and quantum noise, but rely on plane-wave approximations that neglect the spatial structure of the fields [6–10]. On the other hand, spatial multimode treatments incorporate higher orders of spatial modes to successfully describe the transfer of transverse spatial structure between interacting beams. However, they are commonly restricted to the first orders of perturbative descriptions, effectively reducing the interaction to a single-photon picture and obscuring its intrinsically multiphoton statistical nature [11–17].

In this work, we develop a comprehensive spatially multimode quantum theory of PC that explicitly connects the spatial structure of the interacting fields with the photon statistics of the generated optical state. By combining the Schmidt decomposition of the nonlinear interaction with a complete quantum treatment of parametric amplification, we demonstrate that, for an undepleted pump and a coherent-state seed, an idler that is initially in vacuum evolves into a state whose mean field is the phase conjugate of the seed and which is described by a multimode product of displaced thermal states, where the displacement of each mode is determined by experimentally controllable parameters of the interacting fields. Consequently, the photon-number statistics of the PC field are not solely determined by the nonlinear gain, but are intrinsically dependent on the spatial structure of both the seed, i.e., the field whose spatial structure is phase conjugated, and the pump. This interplay is illustrated schematically in Fig. 1a. Throughout this work we refer to the three interacting fields as the pump, which drives the nonlinear interaction; the signal, into which a coherent state, the seed, is injected; and the idler, the generated PC field.

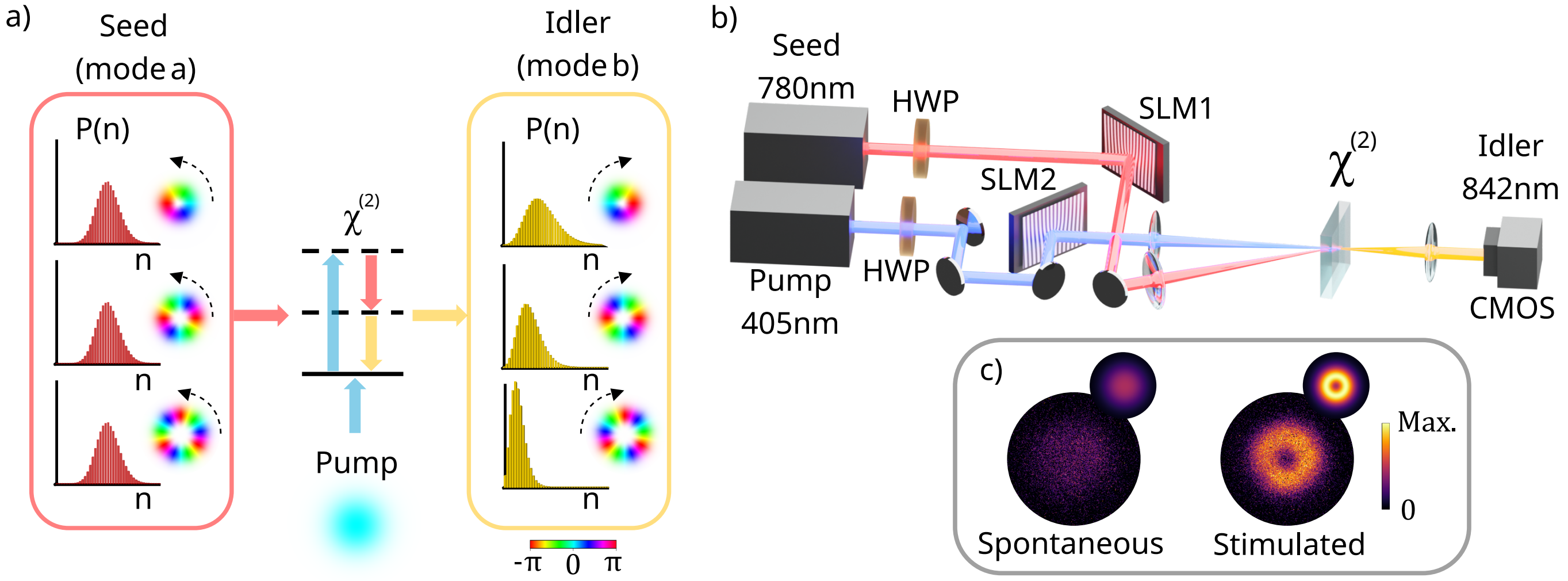

**Fig. 1.** (a) Concept. A spatially structured coherent state, the seed, is injected into the signal mode $a$ of a pumped $\chi^{(2)}$ crystal. Through stimulated parametric down-conversion (StimPDC), the mean field of the idler mode $b$ acquires a spatial structure that corresponds to the phase conjugate of the seed, while its quantum state is a product of displaced thermal states over the Schmidt modes. The photon statistics of the idler field can be engineered through the pump parameters and the spatial structure of the seeded state. (b) Experimental setup. Spatial light modulators shape the pump (405 nm) and seed (780 nm) beams, which drive StimPDC in a BBO crystal. The idler (842 nm) is imaged onto a CMOS camera through a bandpass filter (840/20 nm). (c) Integrating the measured intensity over the full detector area provides a quantity proportional to the mean photon number of the generated idler field.

We experimentally validate the theoretical predictions for the first statistical moment of the PC field and, combining these measurements with our model, we are able to estimate its overall statistical behavior. Finally, we use the framework to investigate how the choice of spatial basis affects the uniformity of both the mean photon number and photon-number fluctuations, identifying the conditions that a spatial basis must fulfill to preserve these quantities across its elements.

Beyond providing a unified description of spatial mode transfer and quantum noise in PC, our framework reveals a fundamental connection between spatial structure and photon statistics that is absent from single-mode descriptions, establishing a general foundation for the quantum manipulation and characterization of spatially structured PC light.

The paper is organized as follows. In Sec. 2, we revisit StimPDC within a single-mode quantum model and derive the reduced state, photon-number distribution and Wigner function of the PC field. In Sec. 3, we extend this treatment to the spatially multimode case through the Schmidt decomposition and obtain closed-form expressions for the mean intensity, total photon number and Mandel parameter of the PC field. In Sec. 4, we compare the predicted mean stimulated photon number of the PC field with measurements for Laguerre-Gaussian seeds and use the model to estimate the Mandel parameter. In Sec. 5, we identify the conditions that a spatial basis must satisfy to preserve the photon-number statistics across its elements and test them with the angular basis. Section 6 concludes.

## 2. SINGLE MODE PHASE CONJUGATION

In this section, we revisit the phenomenon of StimPDC in its three-wave-mixing implementation within a single-mode quantum model, with the aim of establishing the theoretical framework necessary for a better understanding of the spatially multimode PC model developed in the next section. We follow the quantum theory of parametric amplification described in Refs. [6, 7]. Throughout this work we focus on three-wave mixing.

Parametric down-conversion is a fundamental second-order nonlinear optical process in which a pump field of frequency $\omega_p$ interacts with a $\chi^{(2)}$ nonlinear medium, leading to the generation of signal and idler photons at frequencies $\omega_s$ and $\omega_i$, respectively, constrained by energy conservation, $\omega_p = \omega_s + \omega_i$. In StimPDC, a coherent state is seeded into one of the down-converted modes, here the signal, stimulating emission into the idler mode.

In the interaction picture, after phase matching, rotating-wave approximation and undepleted pump approximation, the effective Hamiltonian is [9]

$$\hat{H} = i\hbar \left( \gamma \hat{a}^\dagger \hat{b}^\dagger - \gamma^* \hat{a}\hat{b} \right), \tag{1}$$

where $\hbar$ is the reduced Planck constant, $\gamma = |\gamma|e^{i\phi}$ is the complex parametric gain (proportional to the pump amplitude and the second-order susceptibility $\chi^{(2)}$), and $\hat{a}$, $\hat{b}$ are the bosonic annihilation operators of the signal and idler, respectively, satisfying $[\hat{a}, \hat{a}^\dagger] = [\hat{b}, \hat{b}^\dagger] = 1$. The time evolution of the operators is given by

$$\hat{a}(t) = \hat{a}(0)\cosh r + e^{i\phi}\hat{b}^\dagger(0)\sinh r, \tag{2}$$

$$\hat{b}(t) = \hat{b}(0)\cosh r + e^{i\phi}\hat{a}^\dagger(0)\sinh r, \tag{3}$$

where $r = |\gamma|t$ is the squeezing parameter. Eq. 2 and Eq. 3 are the canonical two-mode Bogoliubov transformation that preserves the bosonic commutation relations and is implemented by a unitary two-mode squeezing operator $\hat{S} = \exp\left(\gamma t\,\hat{a}^\dagger\hat{b}^\dagger - \gamma^* t\,\hat{a}\hat{b}\right)$ [9].

For StimPDC, we take the initial state to be $|\psi(0)\rangle = |\alpha\rangle_a |0\rangle_b$. Our primary interest is the idler field, mode $b$, which is commonly referred to as the phase-conjugated field for reasons we will show. Accordingly, we do not examine in detail the evolution or photon statistics of the signal field, mode $a$. The corresponding average photon number in the idler mode follows directly from Eq. 3 as $\langle \hat{n}_b \rangle = \langle\psi(0)|\,\hat{b}^\dagger(t)\hat{b}(t)\,|\psi(0)\rangle$, yielding

$$\langle \hat{n}_b \rangle = \left(|\alpha|^2 + 1\right)\sinh^2 r. \tag{4}$$

The result naturally separates into a stimulated contribution, $|\alpha|^2 \sinh^2 r$, associated with the seed, a coherent state $|\alpha\rangle_a$ in the signal mode, and a spontaneous contribution, $\sinh^2 r$, originating from vacuum fluctuations.

To gain insight into the photon-number statistics of the total idler field, we consider the Mandel parameter $Q = \frac{\langle \hat{n}_b^2 \rangle - \langle \hat{n}_b \rangle^2}{\langle \hat{n}_b \rangle} - 1$, which quantifies the deviation of the photon-number distribution from Poissonian statistics. A coherent state satisfies $Q = 0$, while $Q < 0$ and $Q > 0$ correspond to sub-Poissonian and super-Poissonian statistics, respectively [9]. Using normal ordering and the initial state, previously defined as $|\psi(0)\rangle = |\alpha\rangle_a |0\rangle_b$, we obtain

$$Q = \frac{(2|\alpha|^2 + 1)}{(|\alpha|^2 + 1)} \sinh^2 r \geqslant 0. \tag{5}$$

Thus, for any nonzero squeezing parameter, $r > 0$, the idler field exhibits super-Poissonian photon-number statistics. In the limit of a strong seed, $|\alpha|^2 \gg 1$, the Mandel parameter approaches the $r$-dependent value $Q \to 2\sinh^2 r$.

Another quantity of interest is the normalized second-order coherence function at zero delay, $g^{(2)}(0) = 1 + \frac{Q}{\langle \hat{n}_b \rangle}$, which is more commonly used in experimental measurements to characterize the photon-number statistics of a field. Substituting Q (Eq. 5) and the mean photon number of the idler field (Eq. 4) into this expression yields

$$g^{(2)}(0) = 1 + \frac{2|\alpha|^2 + 1}{(|\alpha|^2 + 1)^2} \geqslant 1. \tag{6}$$

It is worth noting that, in the limit of a strong seed, $|\alpha|^2 \gg 1$, then $g^{(2)}(0) \to 1$, which is commonly associated with a coherent state. However, in the same limit, $Q > 0$, indicating a deviation from coherent-state statistics. This apparent discrepancy is not a contradiction. While the Mandel parameter $Q$ is sensitive to the excess noise relative to the mean photon number, $g^{(2)}(0)$ is an intensive, ratio-based quantity that is normalized by $\langle \hat{n}_b \rangle^2$. As the seed amplitude $|\alpha|$ increases, the mean photon number, $\langle \hat{n}_b \rangle \sim |\alpha|^2 \sinh^2 r$, becomes increasingly dominant, causing the excess noise to become negligible in relative terms. Consequently, the condition $g^{(2)}(0) = 1$ is necessary but not sufficient to establish full coherence. Higher-order coherence functions $g^{(n)}(0)$ can remain different from unity and therefore reveal that the state deviates from a coherent state.

Since $g^{(2)}(0)$ and $Q$ capture only the first two moments of the photon-number distribution, we determine the reduced density operator of the idler, from which all its statistical properties can be obtained directly. We consider the complete quantum state after the StimPDC evolution, $|\psi(t)\rangle = \hat{S}\,|\alpha\rangle_a |0\rangle_b = \hat{S}\hat{D}_a(\alpha)\,|0\rangle_a |0\rangle_b$, and trace out the signal mode, yielding

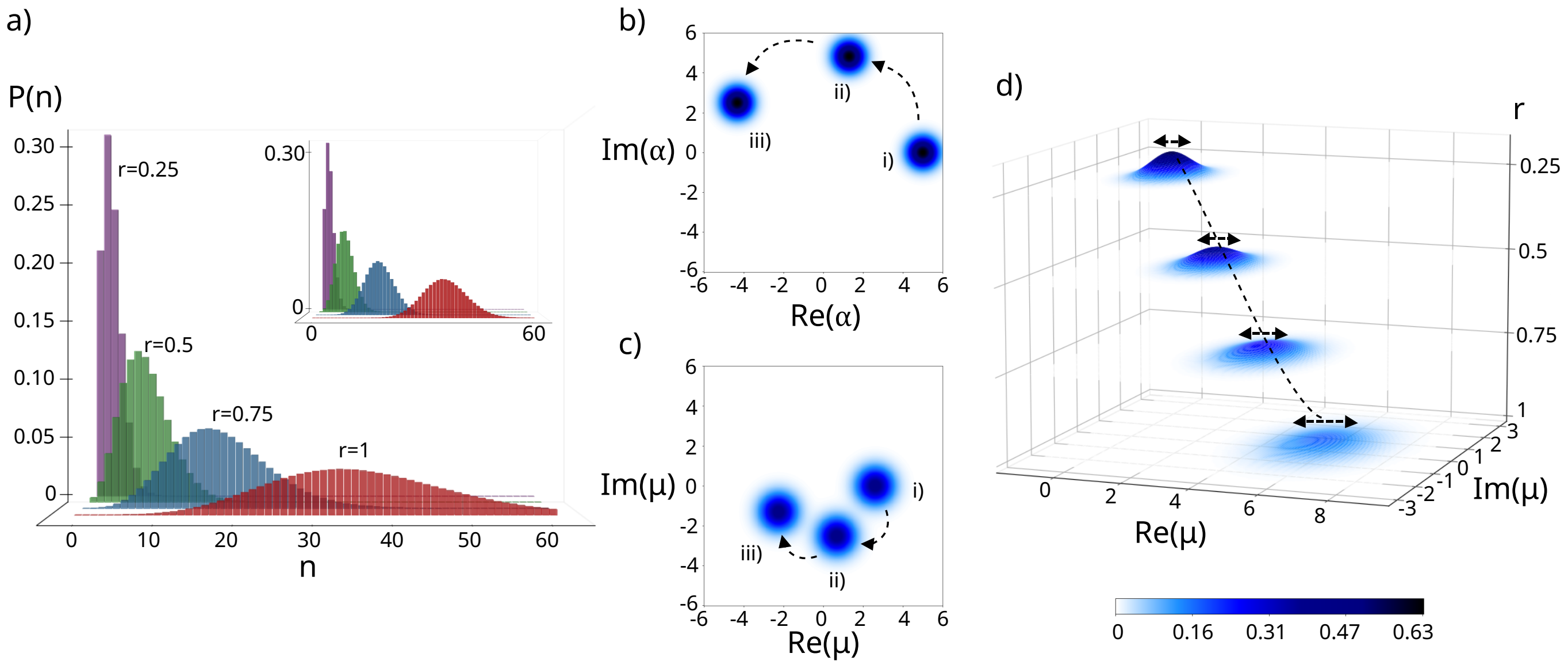

**Fig. 2.** (a) Photon-number distribution of the idler field for $\alpha = 5$ and different squeezing parameters $r$. The inset shows the corresponding distribution for a coherent state with the same mean photon number, highlighting the deviation from Poissonian statistics. (b) Wigner function of the seed (a coherent state) for different phases $\arg(\alpha) =$ i) $0$, ii) $5\pi/12$, iii) $5\pi/6$. (c) Wigner function of the idler field at $r = 0.5$ for the same seed phases. As the seed phase rotates counterclockwise, the idler rotates clockwise by the same angle, showing PC from the seed to the idler field. (d) Wigner function of the idler field for increasing squeezing parameter $r \in \{0.25, 0.5, 0.75, 1\}$ spaced vertically for clarity, illustrating the increasing displacement and width (black dashed arrow) of the idler state.

$$\hat{\rho}_b = \hat{D}(\beta)\,\hat{\rho}_{\text{th}}(n^{\text{th}})\,\hat{D}^\dagger(\beta). \tag{7}$$

The resulting reduced density operator of the idler corresponds to a displaced thermal state, where the mean thermal photon number is given by $n^{\text{th}} = \sinh^2 r$, while the displacement $\beta = \alpha^* e^{i\phi} \sinh r$ carries the mean-field amplitude of the PC field. This result demonstrates that, in the StimPDC process, the idler field corresponds to the phase-conjugated field of the input seed field.

In particular, the photon number distribution is given by $P(n) = \langle n|\,\hat{\rho}_b\,|n\rangle$. Using the density operator obtained in Eq. 7, we obtain $P(n) = \sum_m \frac{(\sinh^2 r)^m}{(1+\sinh^2 r)^{m+1}} \left|\langle n|\,\hat{D}(\beta)\,|m\rangle\right|^2$. Therefore, the photon-number statistics are determined by the matrix elements of the displacement operator between number states, $\langle n|\,\hat{D}(\beta)\,|m\rangle$. Using Eq. (B5) of Ref. [18] for these matrix elements, we obtain

$$P(n) = \frac{\tanh^{2n} r}{\cosh^2 r} \exp\left(-|\alpha|^2 \tanh^2 r\right) L_n\left(-\frac{|\alpha|^2}{\cosh^2 r}\right), \tag{8}$$

where $L_n(x)$ denotes the $n$-th Laguerre polynomial. Figure 2a shows the resulting photon-number distribution for different values of the squeezing parameter $r$, illustrating the characteristic broadening of the distribution associated with super-Poissonian photon-number statistics.

The Wigner function is defined through the symmetric-ordered characteristic function $\chi_W(\lambda) = \text{Tr}[\hat{\rho}\hat{D}(\lambda)]$. For the thermal state $\chi_W^{\text{th}}(\lambda) = \exp\left[-(n^{\text{th}} + \frac{1}{2})|\lambda|^2\right]$. Displacement shifts the characteristic function by $\chi_W(\lambda) \rightarrow \chi_W(\lambda)e^{\lambda\beta^* - \lambda^*\beta}$, giving $\chi_W(\lambda) = \exp\left[-\left(n^{\text{th}} + \frac{1}{2}\right)|\lambda|^2 + \lambda\beta^* - \lambda^*\beta\right]$. The Wigner function is its Fourier transform:

$$W(\mu) = \frac{2}{\pi \cosh 2r} \exp\left(-\frac{2|\mu - \beta|^2}{\cosh 2r}\right). \tag{9}$$

The Wigner function is a positive Gaussian in phase space, centered at $\beta = \alpha^* e^{i\phi} \sinh r$, with variance $\sigma^2 = \cosh(2r)/4$.

In summary, three aspects are worth emphasizing to understand the physical content of these results. **1.-** An ideal phase conjugator maps a field amplitude $\alpha$ onto $\alpha^*$, up to a constant amplitude and phase factor. For the coherent state amplitude $\alpha$ seeded into the signal mode $a$, the displacement $\beta = \alpha^* e^{i\phi} \sinh r$ has precisely this form. The idler mode therefore inherits the phase conjugate of the seed field, as illustrated in Fig. 2b,c: rotating the initial phase of the seed counterclockwise by an amount causes the Wigner function of the idler to rotate in the clockwise direction by the same amount, as expected for a PC field. **2.-** Despite this displacement, the amplification process inevitably amplifies the vacuum fluctuations along with the mean field amplitude, thereby destroying the minimum-uncertainty character of the initial coherent state seed. The idler is consequently a displaced thermal state whose excess noise increases with the squeezing parameter $r$, as shown in Fig. 2d. **3.-** Although StimPDC faithfully transfers the mean-field amplitude through PC, the accompanying noise is an unavoidable consequence of quantum amplification. This intrinsic quantum noise is a well-known fundamental feature of PC processes and imposes a quantum limit on the PC of single photons [8, 19].

## 3. MULTIMODE PHASE CONJUGATION

Unlike the single-mode description, where the interaction is restricted to a single pair of modes, a structured field generally involves a coherent superposition of multiple spatial modes, each experiencing a different nonlinear coupling strength. In this section we describe how the PC process acts across the complete spatial mode structure of the idler field.

Within the undepleted pump approximation, the multimode interaction Hamiltonian can be expressed as $\hat{H} = i\hbar\Gamma \int d\mathbf{q}_s d\mathbf{q}_i F(\mathbf{q}_s, \mathbf{q}_i)\hat{a}^\dagger(\mathbf{q}_s)\hat{b}^\dagger(\mathbf{q}_i) + \text{H.c.}$, where $\mathbf{q}_s$ and $\mathbf{q}_i$ are the transverse momenta of the signal and idler fields and $\Gamma$ is the parametric gain, proportional to the pump amplitude and to the second-order susceptibility $\chi^{(2)}$. The function $F(\mathbf{q}_s, \mathbf{q}_i)$ is the two-photon amplitude [20]. This function fully characterizes the spatial structure of the nonlinear interaction and depends both on the transverse profile of the pump beam and on the phase-matching conditions imposed by the nonlinear medium.

By performing the Schmidt decomposition of the two-photon amplitude together with the Bloch-Messiah reduction [20], the Hamiltonian can be diagonalized into a set of independent paired spatial modes, yielding

$$\hat{H} = i\hbar\Gamma \sum_{l,p} \sqrt{\lambda_{lp}} \left(\hat{A}_{lp}^\dagger \hat{B}_{lp}^\dagger - \hat{A}_{lp}\hat{B}_{lp}\right). \tag{10}$$

Here, $\hat{A}_{lp} = \int d\mathbf{q}_s v_{l,p}^*(\mathbf{q}_s)\hat{a}(\mathbf{q}_s)$ and $\hat{B}_{lp} = \int d\mathbf{q}_i u_{l,p}^*(\mathbf{q}_i)\hat{b}(\mathbf{q}_i)$, where $\hat{A}_{lp}$ ($\hat{B}_{lp}$) annihilates a photon in the $lp$-th signal (idler) Schmidt mode. Here, $\lambda_{lp}$ are the Schmidt eigenvalues. Because the transverse momentum is two-dimensional, the Schmidt modes can be labeled by two indices. The key attribute of this decomposition is that each Schmidt mode pair $(l, p)$ evolves under its own independent Hamiltonian $\hat{H}_{lp}$ with an effective squeezing parameter set by the corresponding eigenvalue $\lambda_{lp}$.

In the Heisenberg picture, the time evolution of each mode pair can be written as

$$\hat{A}_{lp}(t) = \hat{A}_{lp}(0) \cosh r_{lp} + \hat{B}_{lp}^\dagger(0) \sinh r_{lp}, \tag{11}$$

$$\hat{B}_{lp}(t) = \hat{B}_{lp}(0) \cosh r_{lp} + \hat{A}_{lp}^\dagger(0) \sinh r_{lp}, \tag{12}$$

where $r_{lp} = G\sqrt{\lambda_{lp}}$, where $G = \int \Gamma\, dt$ is the total integrated parametric gain. These expressions correspond to two-mode squeezing transformations, where modes with larger $\lambda_{lp}$ experience a larger squeezing parameter.

In StimPDC, the input state in the idler field corresponds to the vacuum, while the signal field is initially seeded with a coherent state. To address the most general scenario, we consider a seed field with transverse profile $\mathcal{E}_{\text{seed}}(\mathbf{q}_s)$, which can be decomposed as

$$\alpha_{lp} = \int d\mathbf{q}_s\; v_{lp}^*(\mathbf{q}_s)\,\mathcal{E}_{\text{seed}}(\mathbf{q}_s), \tag{13}$$

with $\sum_{lp} |\alpha_{lp}|^2 = |\alpha|^2_{\text{seed}} = \langle\hat{N}_{\text{seed}}\rangle$. Therefore, the initial state is $|\psi(0)\rangle = \bigotimes_{l,p} |\alpha_{lp}\rangle_{A_{lp}} \otimes |0\rangle_{B_{lp}}$.

Because the Schmidt decomposition diagonalizes the interaction Hamiltonian into independent two-mode squeezers, the global unitary factorizes over Schmidt pairs $(l, p)$. Tracing over the signal subsystem therefore yields a product state over the idler Schmidt modes,

$$\hat{\rho}_b = \bigotimes_{l,p} \hat{D}(\beta_{lp})\,\hat{\rho}_{\text{th}}(n_{lp}^{\text{th}})\,\hat{D}^\dagger(\beta_{lp}). \tag{14}$$

This first result is particularly noteworthy. In spontaneous parametric down-conversion, without seeding, the idler state associated with each Schmidt mode is a thermal state described by $\hat{\rho}_{\text{th}}(n_{lp}^{\text{th}})$, where the average thermal photon number is given by $n_{lp}^{\text{th}} = \sinh^2(r_{lp})$. When the process is seeded with a spatial multimode coherent state in the signal field, each Schmidt mode of the idler field is described by a displaced thermal state, where the displacement is $\beta_{lp} = \alpha_{lp}^* \sinh(r_{lp})$. Once again, this displacement corresponds precisely to the phase conjugate of the coherent state component that stimulates the $(l, p)$ Schmidt mode, while each mode is amplified by the amplification factor $\sinh(r_{lp})$. This overlap structure dependence is the key quantity governing the multimode PC process: a seed that is perfectly matched to a single Schmidt mode stimulates only that mode, while a seed with an arbitrary transverse profile distributes its amplitude across the full Schmidt basis. This allows for the mean photon number $\langle \hat{N}_{lp} \rangle$, the Mandel $Q$ parameter $Q_{lp}$ and photon-number distribution $P_{lp}(n)$ to each apply to each mode under the substitutions $\hat{n} \to \hat{N}_{lp}$, $\alpha \to \alpha_{lp}$ and $r \to r_{lp}$, following directly from Eqs. 4, 5 and 8 respectively.

To gain further physical insight into the multimode PC process, we examine the mean field of the idler. Expanding the idler field operator in transverse momentum space in the Schmidt basis, $\hat{E}(\mathbf{q}_i) = \sum_{lp} u_{lp}(\mathbf{q}_i) \hat{B}_{lp}(t)$, the mean field is given by $\langle \hat{E}(\mathbf{q}_i) \rangle$. Applying Eq. 12 directly, we obtain

$$\langle \hat{E}(\mathbf{q}_i) \rangle = \sum_{lp} u_{lp}(\mathbf{q}_i) \alpha_{lp}^* \sinh(r_{lp}). \tag{15}$$

This result reveals that PC acquires two flavors in the multimode framework. The first is PC in the space of modal amplitudes, which is explicitly manifested by the complex-conjugated coefficient $\alpha_{lp}^*$. That is, each Schmidt-mode component of the generated field carries a complex amplitude that is conjugated with respect to the corresponding component of the seeded field. This definition of PC is the direct multimode extension of the single-mode model. The second is a modal conjugation process, which arises from the mode-to-mode mapping imposed by the Schmidt decomposition. When a seed field $\mathcal{E}_{\text{seed}}(\mathbf{q}_s)$ is matched to the signal Schmidt modes $v_{lp}(\mathbf{q})$, it stimulates the corresponding partner modes $u_{lp}(\mathbf{q})$ in the idler field. Moreover, as shown in the following section, for a Gaussian pump beam the two Schmidt-mode families are related by complex conjugation, such that $u_{lp}(\mathbf{q}) = v_{lp}^*(\mathbf{q})$. In this case, the modal conjugation itself corresponds to spatial PC.

We now turn our attention to the statistical properties of the idler field. We begin by calculating its mean intensity, which is given by

$$\begin{aligned} I(\mathbf{q}_i) = &\left| \sum_{lp} u_{lp}(\mathbf{q}_i)\, \alpha_{lp}^* \sinh(r_{lp}) \right|^2 + \\ &\sum_{lp} \left| u_{lp}(\mathbf{q}_i) \right|^2 \sinh^2(r_{lp}). \end{aligned} \tag{16}$$

This result separates the stimulated and spontaneous contributions to the mean intensity [15]. The stimulated term, the first term in Eq. 16, contains cross-mode interference contributions of the form $u_{lp} u_{l'p'}^*$ when expanded, which arise from the induced coherence transferred from the seed field to the idler through the StimPDC process. The second term, corresponding to the spontaneous contribution contains no such interference. The mean spontaneous intensity is an incoherent weighted sum of Schmidt mode intensity profiles, reflecting the absence of any preferred phase reference in the vacuum-seeded modes [20]. For the same reason this term does not contribute to the mean field of the idler (Eq. 15).

Integrating over all transverse momenta, one obtains the total mean photon number in the idler field

$$\langle \hat{N}_{\text{tot}} \rangle = \sum_{lp} (\langle \hat{N}_{\text{seed}} \rangle |\tilde{\alpha}_{lp}|^2 + 1) \sinh^2(r_{lp}), \tag{17}$$

which separates as $\langle \hat{N}_{\text{tot}} \rangle = \langle \hat{N}_{\text{spont}} \rangle + \langle \hat{N}_{\text{stim}} \rangle$, with

$$\langle \hat{N}_{\text{spont}} \rangle = \sum_{lp} \sinh^2(r_{lp}), \tag{18}$$

$$\langle \hat{N}_{\text{stim}} \rangle := \langle \hat{N}_{\text{seed}} \rangle \sum_{lp} |\tilde{\alpha}_{lp}|^2 \sinh^2(r_{lp}), \tag{19}$$

here $\tilde{\alpha}_{lp} = \alpha_{lp} / \sqrt{\langle \hat{N}_{\text{seed}} \rangle}$ denotes the modal overlap of Eq. 13 normalized by the square root of the total number of seed photons, so that $\sum_{lp} |\tilde{\alpha}_{lp}|^2 = 1$ and $|\tilde{\alpha}_{lp}|^2$ is the fraction of seed photons in the $(l, p)$ Schmidt mode. Therefore, the stimulated contribution to the mean photon number can be isolated from the spontaneous background by subtracting the unseeded measurement.

To gain insight into the photon-number statistics of the total idler field, we compute the total Mandel $Q$ parameter of the PC field. Using Eq. 12, we obtain (see Supplementary Material for details)

$$Q_{\text{tot}} = \frac{\sum_{lp} (2 \langle \hat{N}_{\text{seed}} \rangle |\tilde{\alpha}_{lp}|^2 + 1) \sinh^4 r_{lp}}{\sum_{lp} (\langle \hat{N}_{\text{seed}} \rangle |\tilde{\alpha}_{lp}|^2 + 1) \sinh^2 r_{lp}}. \tag{20}$$

This quantity is strictly positive, demonstrating that the idler field always exhibits super-Poissonian statistics.

This framework establishes a direct connection between the spatial structures of the pump and the seed, the latter being the field whose spatial structure is to be phase conjugated, and the resulting photon-number statistics of the generated PC field. In particular, we provide closed-form expressions for the spatially resolved intensity, total photon number, and Mandel parameter for an arbitrary spatially structured seed, enabling quantitative predictions of both the mean field and its fluctuations. These results form the basis for the experimental investigation presented in the following section, where we test the predictions of our formulation.

## 4. EXPERIMENTS

Previous studies have experimentally demonstrated PC of structured light [14, 21]. Here, our goal is to investigate how the photon statistics of the PC fields are modified by the nonlinear interaction. As discussed in the previous section, the photon statistics of the generated PC field are governed by the squeezing parameter $r_{lp}$ of each $(l, p)$ Schmidt mode and the modal stimulation coefficients $\tilde{\alpha}_{lp}$ (Eq. 13). Here, we demonstrate that both quantities can be experimentally controlled through the spatial properties of the pump and seed fields. Moreover, the availability of analytical expressions for $r_{lp}$ and $\tilde{\alpha}_{lp}$ enables a direct quantitative comparison between the measured normalized stimulated idler photon numbers and the predictions of our multimode quantum model.

To experimentally control the coefficients $r_{lp}$, we consider a specific yet broadly representative configuration in which a Gaussian pump beam, with waist $w_p$ and Rayleigh range $z_R$, is focused into a nonlinear crystal of length $L$. For this geometry, and in the paraxial approximation, the spatial Schmidt modes of the nonlinear interaction are given by Laguerre-Gaussian (LG) modes, i.e. $u_{lp} \to \mathcal{LG}_{l,p}$ and $v_{lp} \to \mathcal{LG}_{-l,p}$, with a characteristic waist determined by the pump geometry and crystal length $w_{\text{Schmidt}} = w_p \left(2L/z_R\right)^{1/4}$, as established in Ref. [22]. This spatial PC process is represented in Fig. 1a. Consequently, the Schmidt-mode indices can be identified with the azimuthal $l$ and radial $p$ indices of the LG basis. The corresponding Schmidt coefficients take the analytically simple form $\sqrt{\lambda_{lp}} = (1 - \mu^2)\mu^{2p+|l|}$, with $\mu = \left|\frac{\sqrt{L/2z_R}-1}{\sqrt{L/2z_R}+1}\right|$. Since the squeezing parameter of the $(l, p)$ Schmidt mode is related to the Schmidt coefficient through $r_{lp} \propto \sqrt{\lambda_{lp}}$, this provides a direct experimental means of controlling the distribution of nonlinear gain across the spatial modes.

The modal stimulation coefficients $\tilde{\alpha}_{lp}$ can likewise be controlled through the spatial properties of the seed field. In our experiment, we seed the nonlinear interaction with LG modes, with modal numbers $l_s$ and $p_s$, whose waist $w_s$ is deliberately chosen to differ from the characteristic Schmidt-mode waist $w_{\text{Schmidt}}$. Consequently, the seed is not generally matched to a single Schmidt mode but instead has a finite projection onto multiple modes of the Schmidt basis. For the present configuration, the corresponding overlap coefficients $\tilde{\alpha}_{lp}^{l_s p_s}$ can be calculated analytically from the spatial overlap between LG modes with different beam waists, for which a closed-form expression is available [23].

A schematic of the experimental setup is shown in Fig. 1b. Both the pump (405 nm) and the seed (780 nm) are continuous-wave lasers. In order to control both the beam waist and spatial mode of the pump and seeded fields, each beam diffracts off of a spatial light modulator displaying a phase grating which causes the first order of diffraction to correspond to the desired beam waist and spatial mode. Both beams are then imaged onto a $L = 2$ mm BBO crystal cut for type-II phase matching, with a pump power of 2 mW. Before the crystal, we verified with a power meter, whose sensor area is larger than the beam, that every seeded mode of a given basis had the same power. The idler field (842 nm) is transmitted through a bandpass filter centered at 840 nm with a 20 nm bandwidth and imaged onto a CMOS camera with a pixel size of $3.45 \times 3.45\ \mu m^2$. For each configuration, we record three images with the same exposure time of 0.5 s: with both beams incident on the crystal (total field), with the seed blocked before the crystal (spontaneous field), and with both beams blocked (background). After background subtraction, quantities proportional to the average photon numbers of the total and spontaneous fields are obtained by integrating the recorded intensity over the full sensor (Fig. 1c).

Our experiment operates in the low-gain regime ($r_{lp} \ll 1$), where $\sinh^2(r_{lp}) \approx r_{lp}^2$ (see Supplementary Material). This check is performed for $w_p = 300\ \mu m$, the configuration with the largest squeezing parameters; for $w_p = 600\ \mu m$ the squeezing parameters are smaller, and the approximation therefore also holds. Consequently, the experimentally measured stimulated photon number is expected to scale as $\langle \hat{N}_{\text{stim}} \rangle_{\text{Expt.}} \propto G^2 \langle \hat{N}_{\text{seed}} \rangle \sum_{lp} |\tilde{\alpha}_{lp}^{l_s p_s}|^2 \lambda_{lp}$. Here, the proportionality factor accounts for unavoidable experimental losses and detector inefficiencies, which prevent direct access to the absolute number of photons generated in the idler field. In addition, the absolute values of the seed photon number $\langle \hat{N}_{\text{seed}} \rangle$ and the overall nonlinear coupling strength $G$ are not directly accessible with sufficient accuracy. These experimentally inaccessible factors can be eliminated by normalizing the measured stimulated idler photon number to the corresponding sum over all recorded spatial modes. This normalization cancels the prefactor because it is common to all modes: every seeded mode had the same power, and the idler image of every mode, including the widest LG profiles, was fully contained within the detector without clipping. The experimentally accessible quantity is therefore

$$\langle \hat{N}_{\text{stim}}^{l_s p_s} \rangle_{\text{Expt.}}^{\text{norm}} = \frac{\sum_{lp} |\tilde{\alpha}_{lp}^{l_s p_s}|^2 \lambda_{lp}}{\sum_{lp} \left( \lambda_{lp} \sum_{l_s p_s} |\tilde{\alpha}_{lp}^{l_s p_s}|^2 \right)}. \tag{21}$$

The theoretical plots of the mean photon number in the idler field are shown in Fig. 3a for a Gaussian pump beam with a waist of $w_p = 300\ \mu m$, and in Fig. 3b for $w_p = 600\ \mu m$. In both cases, the field is seeded with LG modes having azimuthal indices $l_s \in [-10, 10]$ and radial index $p_s = 0$, all prepared with a fixed waist of $w_s = 300\ \mu m$. Figures 3d, e compare the theoretical predictions of Eq. 21, with the corresponding experimental results. The seed power for each LG mode was set to approximately $900\ \mu W$. For both configurations, the measured stimulated photon numbers are in good agreement with the theoretical predictions.

A commonly employed approach to characterize the photon statistics of an optical field is to measure the normalized second-order coherence function at zero delay, $g^{(2)}(0)$. However, in our particular case, as discussed in Sec. 2, this parameter does not provide sufficient information to fully characterize the field. Ideally, one would measure higher-order coherence functions, $g^{(n)}(0)$, to obtain a more complete description of the photon-number statistics. Instead, we estimate the Mandel $Q_{\text{tot}}$ parameter by determining all the quantities required in Eq. 20.

As established before, the squeezing parameters $r_{lp}$ of the $(l, p)$ Schmidt modes and the modal stimulation coefficients $\tilde{\alpha}_{lp}^{l_s p_s}$ can be determined theoretically. The measurements in Fig. 3 test their combined effect through the weighted sum in Eq. 21. The remaining parameter is the total number of photons effectively seeded into the process, $\langle \hat{N}_{\text{seed}} \rangle$. With our approach, in the low-gain regime ($r_{lp} \ll 1$), it is possible to directly estimate the average number of seeded photons participating in the measured stimulated process from direct measurements of the total generated photon number and its spontaneous contribution. Using Eqs. 17 and 18 we obtain

$$\langle \hat{N}_{\text{seed}} \rangle_{\text{Estim.}} = \frac{\langle \hat{N}_{\text{tot}} \rangle_{\text{Expt.}} - \langle \hat{N}_{\text{spont}} \rangle_{\text{Expt.}}}{\langle \hat{N}_{\text{spont}} \rangle_{\text{Expt.}}} \frac{1}{\sum_{lp} |\tilde{\alpha}_{lp}^{l_s p_s}|^2 \lambda_{lp}}. \tag{22}$$

Eq. 22 uses the stimulated emission itself as a self-calibrating measure of the photon population participating coherently in the nonlinear interaction. In principle, the spontaneous contribution in the denominator is not required. However, as discussed above, its inclusion allows us to eliminate experimentally inaccessible prefactors, such as unavoidable optical losses, detector inefficiencies, exposure times, and the overall gain factor $G$. Since all images are recorded with the same exposure time and the background is subtracted from both, the common factors are the collection and detection efficiencies, the exposure time and $G^2$.

Fig. 4a,b show the estimated mean seed photon number per mode, $\langle \hat{N}_{\text{seed}} \rangle_{\text{Estim.}}$, for the cases considered previously. In principle, this quantity should be independent of the particular spatial mode used. In both plots, however, we observe deviations

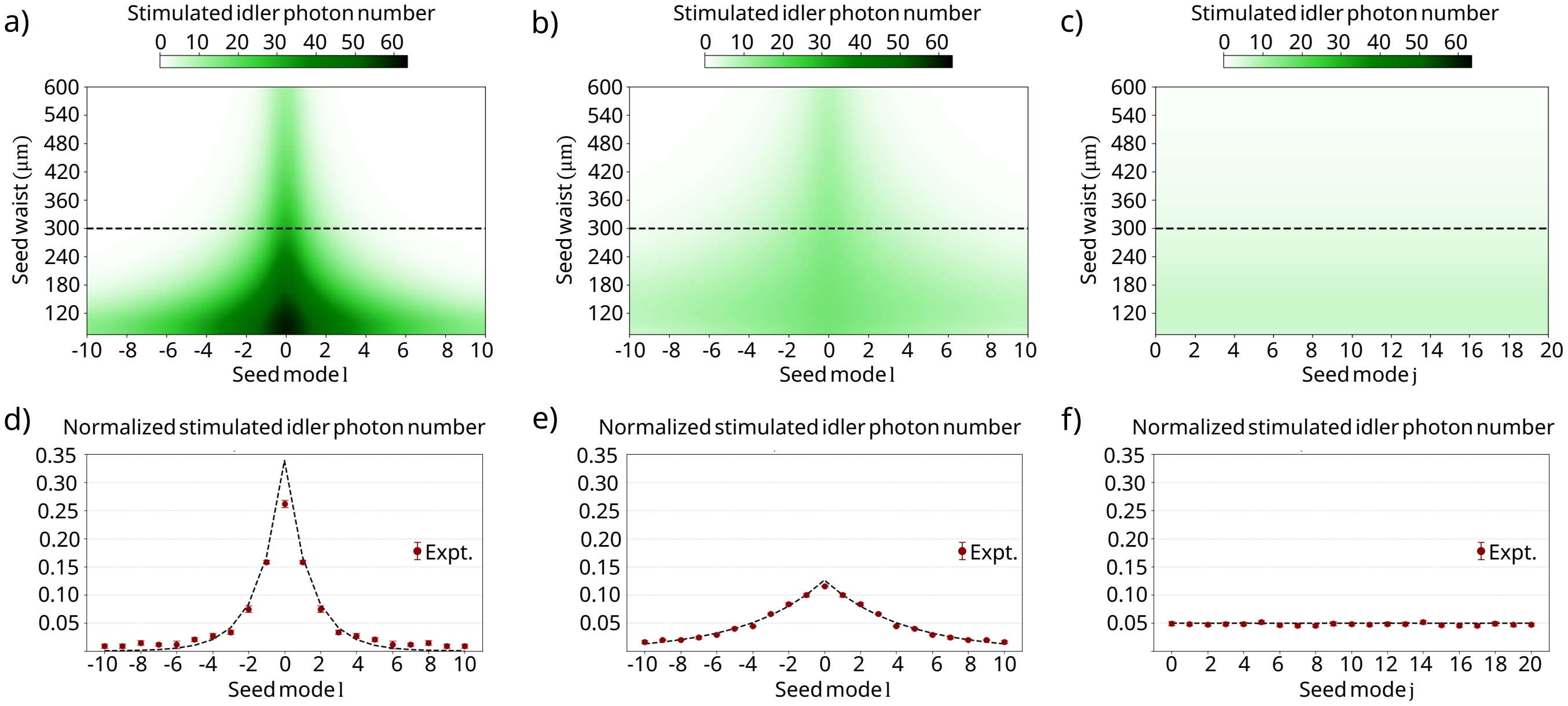

**Fig. 3.** Theoretical mean stimulated photon number of the idler field at $G = 1$, as a function of the seed waist $w_s$ and seed mode, for a Gaussian pump with waist (a) $w_p = 300\ \mu m$ and (b) $w_p = 600\ \mu m$. In both cases, the seed consists of LG modes with azimuthal index $l_s \in [-10, 10]$. (c) Corresponds to a Gaussian pump with $w_p = 600\ \mu m$ and 21 different seeded angular (ANG) modes, labeled by $j$. (d)-(f) Normalized stimulated photon number (Eq. 21) along the dashed line $w_s = 300\ \mu m$: theory (dashed line) and experiment (points; error bars are the size of the points). LG seeds give a response peaked at $l_s = 0$ that broadens as the pump waist increases, whereas ANG seeds give a uniform response across the basis.

for large values of $|l_s|$, specifically for $|l_s| > 7$ in Fig. 4a and $|l_s| > 8$ in Fig. 4b. This deviation arises because, for these modes, the calculated overlap $\sum_{lp} |\tilde{\alpha}_{lp}^{l_s p_s}|^2 \lambda_{lp}$ in Eq. 22 is small, so any residual background or noise in the measured stimulated contribution is strongly amplified. The systematic upward trend at both ends of Fig. 4a suggests a small positive residual background rather than random noise alone. For the results shown in Fig. 4a, we therefore exclude data points with a signal-to-noise ratio $\langle \hat{N}_{\text{tot}} \rangle / \langle \hat{N}_{\text{spont}} \rangle \leqslant 1.01$. The remaining data yield an average value of $\langle \hat{N}_{\text{seed}} \rangle_{\text{Estim.}}^{\text{Aver.}} = 3300 \pm 200$. For Fig. 4b, we retain all data points, obtaining $\langle \hat{N}_{\text{seed}} \rangle_{\text{Estim.}}^{\text{Aver.}} = 3210 \pm 90$. It is worth noting that these two values are in good agreement.

Using these values, we can estimate the normalized Mandel parameter $Q_{\text{tot}}/G^2$. This normalization removes the dependence on the gain parameter $G$, which is not directly accessible experimentally (see Supplementary Material). The resulting values for the LG basis are shown in Fig. 4d,e. The behavior of the Mandel parameter predicted for the LG modes arises from the selective stimulation of different Schmidt modes, whereby the seed reweights the modal composition of the generated field. In particular, seeding modes that strongly overlap with the Schmidt modes with the largest $r_{lp}$ increase the effective excess noise of the multimode field, leading to larger values of $Q_{\text{tot}}$, as predicted in Fig. 4d (blue zones of the plot) for the seeded modes with $|l_s| \in [0, 3]$. Interestingly, in our model, the overlap between the seed and Schmidt modes with smaller $r_{lp}$ enhances the mean photon number more than it does to the excess noise, resulting in a reduction of $Q_{\text{tot}}$ from its spontaneous-emission value. The model predicts this in Fig. 4d (red zones of the plot) for the seeded modes with $|l_s| \in [5, 10]$. Furthermore, it is also possible to excite modes that balance these competing effects. In this case, although the average photon number increases significantly, the Mandel parameter remains essentially unchanged with respect to its spontaneous-emission value. This behavior is seen in Fig. 4d by the seeded mode with $|l_s| = 4$. These effects are a direct consequence of the multimode structure of the system and cannot be captured within a single-mode approximation.

Nevertheless, the results presented here should be regarded as model-based estimates of the Mandel parameter, and further experiments are required to directly characterize the photon-number statistics of the PC fields. In particular, the predicted reduction of $Q_{\text{tot}}$ below its spontaneous-emission value follows from Eq. 20: Schmidt modes with small $r_{lp}$ contribute relatively more to the mean photon number than to the excess variance. A direct measurement of the photon-number statistics, for instance through higher-order correlations, is needed to test this prediction.

## 5. FUTURE APPLICATIONS

A particularly relevant application of PC of spatially structured fields is the correction of aberrations induced by atmospheric turbulence. It has been demonstrated that this technique can mitigate the crosstalk generated by turbulence in several paraxial spatial-mode bases [3]. Moreover, more sophisticated quantum key distribution protocols employ weak multiphoton states, such as those used in decoy-state schemes [24]. A key requirement of these protocols is that, for each intensity level (signal or decoy states), the photon-number statistics be identical for all states used to encode the information; different intensity levels, in contrast, intentionally have different photon-number distributions. As shown in the previous section, the LG basis does not fulfill this requirement. However, our formalism provides a framework for identifying spatial-mode bases for which the photon-number statistics are preserved across all members of the basis. In this section, we provide the general conditions required to identify such a basis and give a specific example that satisfies them. In the future, this could enable the development of all-optical approaches for compensating atmospheric turbulence effects in realistic free-space quantum key distribution systems, while maintaining the statistical properties required for secure quantum communications.

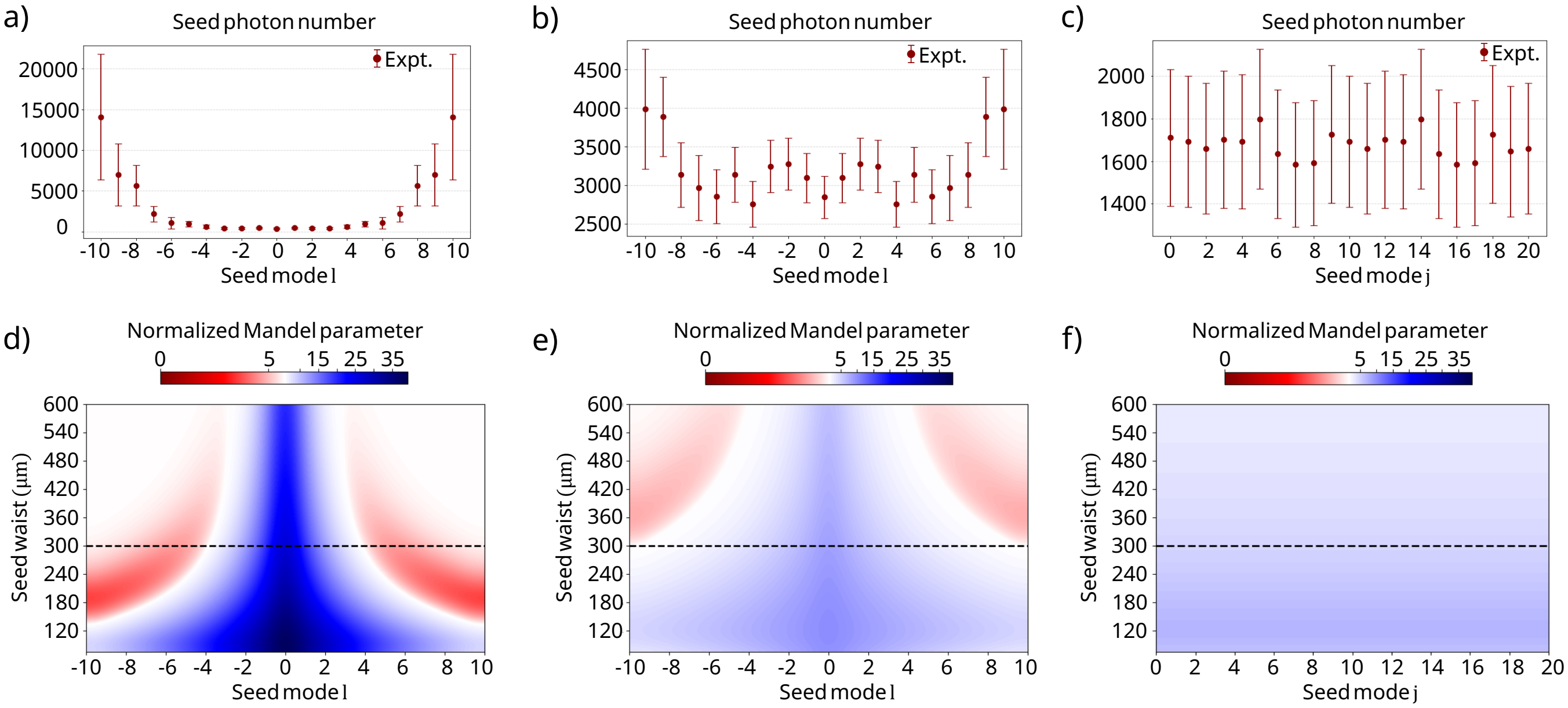

**Fig. 4.** Model-based estimate of the photon-number statistics of the idler. (a)-(c) Seed photon number inferred from the measured total and spontaneous idler photon numbers (Eq. 22) for a Gaussian pump with waist (a) $w_p = 300\ \mu m$ and (b) $w_p = 600\ \mu m$ seeded with LG modes ($l_s \in [-10, 10]$), and (c) $w_p = 600\ \mu m$ seeded with 21 ANG modes. (d)-(f) Normalized Mandel parameter $Q_{\text{tot}}/G^2$ predicted by Eq. 20 with the mode-averaged seed photon number, as a function of seed waist $w_s$ and seed mode; the dashed line marks the measured $w_s = 300\ \mu m$. Blue (red) regions indicate $Q_{\text{tot}}$ above (below) its spontaneous-emission value (white). LG seeds modify $Q_{\text{tot}}$ depending on $l_s$, whereas ANG seeds leave it uniform across the basis.

Since the terms $r_{lp}$ are independent of the seeded state, the main condition for all generated modes to exhibit the same average photon number is that the overlap matrix defined in Eq. 13 be identical for all modes within the basis. In the specific case of a Gaussian pump, this requirement can be interpreted as demanding that all basis elements share the same effective optical diameter. This condition is not satisfied by LG nor Hermite-Gaussian modes [5]. A particularly convenient orthogonal basis fulfilling this condition is provided by the angular (ANG) modes, named after their azimuthally localized intensity distributions given by the modal number $j$ (see examples in Ref. [5]). Each ANG mode is an equal-weight superposition of the LG modes with $l \in [-10, 10]$ and $p = 0$, differing only in the relative phases of its components. Since the Schmidt modes are LG modes, all ANG modes have the same population fractions $|\tilde{\alpha}_{lp}|^2$, and hence the same mean photon number and photon-number statistics. Their explicit construction is given in Ref. [5]. In our experiment, we employ a 21-dimensional ANG basis to enable a direct comparison with the LG basis. The ANG modes are seeded with a fixed waist of $w_s = 300\ \mu m$, while the pump beam has $w_p = 600\ \mu m$. The seed power for each ANG mode is set to approximately 500 $\mu W$ (55% the power of the LG case). As shown in Fig. 3c and Fig. 3f, the ANG basis indeed produces a uniform mean stimulated photon number across all seeded modes.

Using Eq. 22, we estimated the average number of seeded photons for the configurations considered above (Fig. 4c). Averaged over the basis, we obtained $\langle \hat{N}_{\text{seed}} \rangle = 1670 \pm 60$ for the ANG modes (approximately 52% of the LG case, as expected). Since $\langle \hat{N}_{\text{seed}} \rangle^{\text{Aver.}}_{\text{Estim.}}$ is known, Eq. 20 can be used to estimate the normalized Mandel parameter $Q_{\text{tot}}/G^2$. The results are shown in Fig. 4f for the ANG basis. This demonstrates that the mean photon number is homogenized across all basis elements, as measured (Fig. 3f), and that, according to our model, the photon-number statistics are homogenized as well (Fig. 4f).

## 6. CONCLUSIONS

In conclusion, we have shown that nonlinear phase conjugation of spatially structured light is intrinsically a multimode quantum process in which spatial mode structure and photon statistics are directly coupled. By decomposing the StimPDC interaction into independent Schmidt-mode pairs, we find that, for a coherent-state seed, the state of the PC field is a product of displaced thermal states, with the displacement of each mode determined by the seed-Schmidt-mode overlap and its thermal occupation by the corresponding squeezing parameter. This provides a direct connection between experimentally controllable spatial degrees of freedom and the photon-number statistics of the generated field.

Our experiments, combined with the model, show that this connection can be exploited to control the statistical properties of the PC field. The measured stimulated photon numbers follow the predictions of the multimode model for different pump waists and seed spatial modes, while the estimated Mandel parameter reveals substantial mode dependence that cannot be captured by a single-mode description. In particular, different spatial modes can modify the excess photon-number noise depending on how they populate the Schmidt modes of the nonlinear interaction. We further demonstrate that angular modes provide a basis in which both the mean photon number and the estimated photon-number statistics are approximately homogenized across the basis. Direct measurements of higher-order photon correlations will be important for testing these statistical predictions.

The framework developed here provides new avenues for the generation, characterization, control and PC of structured light in quantum nonlinear optical systems, with potential applications to structured-light quantum communications and all-optical compensation of spatial distortions.

**Funding.** This work was supported by the National Science and Engineering Research Council of Canada (NSERC) RGPIN-2026-06045, NSERC Alliance Consortia Quantum grant ALLRP/ 578468-2022, by Alliance Grant - Mitacs Accelerate ALLRP 592522-2023, as well as the Canada Research Chairs program under award 950-231657.

**Disclosures.** The authors declare no conflicts of interest.

**Data availability.** Data underlying the results presented in this paper are available from the corresponding author upon reasonable request.

## REFERENCES

1. S. Singh, B. Sephton, W. T. Buono, *et al.*, “Light correcting light with nonlinear optics,” Adv. Photonics **6**, 026003 (2024).
2. J. Shi, G. Patera, M. I. Kolobov, and S. Han, “Quantum temporal imaging by four-wave mixing,” Opt. Lett. **42**, 3121–3124 (2017).
3. A. A. Aguilar-Cardoso, C. Li, T. J. B. Luck, *et al.*, “All-optical turbulence mitigation for free-space quantum key distribution using stimulated parametric down-conversion,” Optica **13**, 386–394 (2026).
4. J. Zhao, Z. Zhou, and P. D. Lett, “Investigations on phase conjugation based on nondegenerate four wave mixing in a Rb vapor cell,” in *Optical and Quantum Sensing and Precision Metrology,* vol. 11700 S. M. Shahriar and J. Scheuer, eds., International Society for Optics and Photonics (SPIE, 2021), p. 1170021.
5. A. A. Aguilar-Cardoso, C. Li, T. J. B. Luck, *et al.*, “Tailoring spatial modes produced by stimulated parametric down-conversion,” Phys. Rev. A **112**, 043541 (2025).
6. B. R. Mollow and R. J. Glauber, “Quantum theory of parametric amplification. i,” Phys. Rev. **160**, 1076–1096 (1967).
7. B. R. Mollow and R. J. Glauber, “Quantum theory of parametric amplification. ii,” Phys. Rev. **160**, 1097–1108 (1967).
8. A. L. Gaeta and R. W. Boyd, “Quantum noise in phase conjugation,” Phys. Rev. Lett. **60**, 2618–2621 (1988).
9. R. Birrittella, A. Gura, and C. C. Gerry, “Coherently stimulated parametric down-conversion, phase effects, and quantum-optical interferometry,” Phys. Rev. A **91** (2015).
10. R. J. Birrittella, P. M. Alsing, and C. C. Gerry, “Phase effects in coherently stimulated down-conversion with a quantized pump field,” Phys. review. A/Physical review, A **101** (2020).
11. Z. Y. Ou, L. J. Wang, X. Y. Zou, and L. Mandel, “Coherence in two-photon down-conversion induced by a laser,” Phys. Rev. A **41**, 1597–1601 (1990).
12. L. J. Wang, X. Y. Zou, and L. Mandel, “Induced coherence without induced emission,” Phys. Rev. A **44**, 4614–4622 (1991).
13. P. H. S. Ribeiro, S. Pádua, and C. H. Monken, “Image and coherence transfer in the stimulated down-conversion process,” Phys. Rev. A **60**, 5074–5078 (1999).
14. P. H. S. Ribeiro, D. P. Caetano, M. P. Almeida, *et al.*, “Observation of Image Transfer and Phase Conjugation in Stimulated Down-Conversion,” Phys. Rev. Lett. **87**, 133602 (2001).
15. A. De Oliveira, N. R. Da Silva, R. M. De Araújo, *et al.*, “Quantum Optical Description of Phase Conjugation of Vector Vortex Beams in Stimulated Parametric Down-Conversion,” Phys. Rev. Appl. **14** (2020).
16. T. Permaul, A. Forbes, and T. Konrad, “Quantum optical formulation of difference-frequency generation and optimal cloning of structured light,” J. Opt. Soc. Am. B **43**, 613–619 (2026).
17. M. F. Z. Arruda, M. G. Damaceno, G. H. dos Santos, *et al.*, “Stimulated parametric down-conversion: From foundational coherence to structured light applications,” (2026).
18. K. E. Cahill and R. J. Glauber, “Ordered Expansions in Boson Amplitude Operators,” Phys. Rev. **177**, 1857–1881 (1969).
19. T. J. B. Luck, A. A. Aguilar-Cardoso, C. Li, *et al.*, “Description of single-photon orbital angular momentum conjugation with stimulated parametric down-conversion,” J. Opt. Soc. Am. B **43**, A37–A45 (2026).
20. P. Sharapova, A. M. Pérez, O. V. Tikhonova, and M. V. Chekhova, “Schmidt modes in the angular spectrum of bright squeezed vacuum,” Phys. Rev. A **91** (2015).
21. A. G. De Oliveira, M. F. Z. Arruda, W. C. Soares, *et al.*, “Phase Conjugation and Mode Conversion in Stimulated Parametric Down-Conversion with Orbital Angular Momentum: a Geometrical Interpretation,” Braz. J. Phys. **49**, 10–16 (2018).
22. F. M. Miatto, T. Brougham, and A. M. Yao, “Cartesian and polar Schmidt bases for down-converted photons,” The Eur. Phys. J. D **66** (2012).
23. G. Vallone, “Role of beam waist in laguerre–gauss expansion of vortex beams,” Opt. Lett. **42**, 1097–1100 (2017).
24. D. Bunandar, Z. Zhang, J. H. Shapiro, and D. R. Englund, “Practical high-dimensional quantum key distribution with decoy states,” Phys. Rev. A **91**, 022336 (2015).

# Photon statistics of spatially structured phase-conjugated light: supplemental document

## 1. VARIANCE AND MANDEL $Q$ PARAMETER

We follow the quantum theory of parametric amplification described in Refs. [1, 2]. We begin by calculating $\langle \hat{N}_{\text{tot}}^2 \rangle$:

$$\langle \hat{N}_{\text{tot}}^2 \rangle = \left\langle \left( \sum_{l,p} \hat{n}_{lp} \right)^2 \right\rangle = \left\langle \sum_{l,p} \hat{n}_{lp}^2 + \sum_{(l,p) \neq (l',p')} \hat{n}_{lp} \, \hat{n}_{l'p'} \right\rangle. \tag{S1}$$

Since the reduced idler state is a *product state* over Schmidt modes (Eq. 15 of the main text), the photon-number operators $\hat{n}_{lp}$ associated with distinct modes are statistically independent:

$$\langle \hat{n}_{lp} \, \hat{n}_{l'p'} \rangle = \langle \hat{n}_{lp} \rangle \langle \hat{n}_{l'p'} \rangle, \qquad (l, p) \neq (l', p'). \tag{S2}$$

Using this independence relation Eq. (S2) for the second term, we obtain

$$\langle \hat{N}_{\text{tot}}^2 \rangle = \sum_{l,p} \langle \hat{n}_{lp}^2 \rangle + \sum_{(l,p) \neq (l',p')} \langle \hat{n}_{lp} \rangle \langle \hat{n}_{l'p'} \rangle. \tag{S3}$$

We note that

$$\sum_{(l,p) \neq (l',p')} \langle \hat{n}_{lp} \rangle \langle \hat{n}_{l'p'} \rangle = \langle \hat{N}_{\text{tot}} \rangle^2 - \sum_{l,p} \langle \hat{n}_{lp} \rangle^2, \tag{S4}$$

which allows Eq. Eq. (S3) to be rewritten as

$$\langle \hat{N}_{\text{tot}}^2 \rangle - \langle \hat{N}_{\text{tot}} \rangle^2 = \sum_{l,p} \left[ \langle \hat{n}_{lp}^2 \rangle - \langle \hat{n}_{lp} \rangle^2 \right]. \tag{S5}$$

The second term on the right-hand side is the sum of the variances of all Schmidt modes.

The variance of an individual mode is given by

$$\langle \hat{n}_{lp}^2 \rangle - \langle \hat{n}_{lp} \rangle^2 = \left( 2 \langle \hat{N}_{\text{seed}} \rangle |\tilde{\alpha}_{lp}|^2 + 1 \right) \sinh^4 r_{lp} + \left( \langle \hat{N}_{\text{seed}} \rangle |\tilde{\alpha}_{lp}|^2 + 1 \right) \sinh^2 r_{lp}. \tag{S6}$$

The total Mandel $Q$ parameter is defined as

$$Q_{\text{tot}} = \frac{\langle \hat{N}_{\text{tot}}^2 \rangle - \langle \hat{N}_{\text{tot}} \rangle^2}{\langle \hat{N}_{\text{tot}} \rangle} - 1 \tag{S7}$$

Therefore, using Eq. S5, Eq. S6, and Eq. 18 of the main text, we obtain

$$Q_{\text{tot}} = \frac{\sum_{lp} (2 \langle \hat{N}_{\text{seed}} \rangle |\tilde{\alpha}_{lp}|^2 + 1) \sinh^4 r_{lp}}{\sum_{lp} (\langle \hat{N}_{\text{seed}} \rangle |\tilde{\alpha}_{lp}|^2 + 1) \sinh^2 r_{lp}}. \tag{S8}$$

## 2. LOW AND HIGH-GAIN REGIMES

In PDC, the distinction between the low and high-gain regimes is generally associated with the strength of the nonlinear interaction and, equivalently, with the number of photons generated per spatial mode. In the present work, we define the low-gain regime as the regime in which the approximation $\sinh^2(r_{mn}) \approx r_{mn}^2 = G^2 \lambda_{mn}$ remains valid. This approximation is particularly important because the hyperbolic term $\sinh^2(r_{mn})$ appears in all relevant quantities describing the generated signal field, as discussed in the main text. Consequently, in the high-gain regime, quantities such as the average photon number of the signal field exhibit intrinsically nonlinear scaling with the gain parameter.

The total pump power controls the parametric gain according to the relation $P \propto G^2$. Within our experimental framework, the gain regime can therefore be estimated directly by analyzing the dependence of the stimulated emission on the pump power. In particular, the experimentally measured average number of stimulated photons can be written as

$$\langle \hat{N}_{\text{stim}} \rangle_{\text{Expt.}} \propto \langle \hat{N}_{\text{seed}} \rangle \sum_{mn} |\tilde{\alpha}_{mn}|^2 \sinh^2(r_{mn}). \tag{S9}$$

The proportionality symbol accounts for unavoidable experimental losses and detector inefficiencies, which prevent direct access to the absolute number of photons generated in the signal field. These experimentally inaccessible prefactors can be eliminated by normalizing the measured stimulated photon number to the value obtained at the maximum experimentally available pump power. This yields

$$\frac{\langle \hat{N}_{\text{stim}}^{\text{ref}} \rangle_{\text{Expt.}}}{\langle \hat{N}_{\text{stim}} \rangle_{\text{Expt.}}} = \frac{\sum_{mn} |\tilde{\alpha}_{mn}|^2 \sinh^2(r_{mn}^{\text{ref}})}{\sum_{mn} |\tilde{\alpha}_{mn}|^2 \sinh^2(r_{mn})}. \tag{S10}$$

The objective of this measurement is to progressively reduce the pump power $P$ and monitor the scaling behavior of Eq. S10. If the system already operates within the low-gain regime at the reference pump power ($P_{\text{ref}}$), then the low-gain approximation remains valid for all lower powers, and the normalized response scales linearly with the pump power. In contrast, if the maximum pump power lies within the high-gain regime, decreasing the pump power eventually drives the system into the low-gain regime, producing a clear deviation from linear behavior. In this case, Eq. S10 reveals the intrinsically nonlinear nature of the high gain regime. It is worth noting that this method requires at least one measurement in which the pump power traverses the low-gain regime.

In our experiment, the pump waist is fixed using SLM1 to $w_p \approx 300\ \mu\text{m}$, while the seed waist is set with SLM2 to $w_{\text{seed}} \approx 300\ \mu\text{m}$. The reference pump power is set approximately to $300\ \mu\text{W}$. Figure S1 shows the theoretical prediction of Eq. S10 for different values of the gain parameter $G$, together with the corresponding experimental measurements obtained while reducing the pump power from its maximum value down to one tenth of that value. Showing that our experiment operates within the low-gain regime.

It is worth noting that this gain estimation procedure is completely independent of the total number of seeded photons, as can be seen directly from Eq. S10. Furthermore, the estimation can be performed using only the total detected intensity, without explicitly subtracting the spontaneous contribution. This feature enables the use of large photon fluxes, thereby avoiding the need for highly sensitive single-photon detection systems. Nevertheless, by isolating the stimulated contribution through subtraction of the spontaneous background, one simultaneously removes additional sources of technical and background noise that contribute to the total detected signal, leading to an even more precise estimation of the gain regime.

Now that we know that our experiment operates in the low-gain regime, Eqs. (7), (8), and (9) of the main text can be rewritten as:

$$\langle \hat{N}_{\text{tot}} \rangle = G^2 \sum_{mn} \left( \langle \hat{N}_{\text{seed}} \rangle |\tilde{\alpha}_{mn}|^2 + 1 \right) \lambda_{mn}, \tag{S11}$$

$$\langle \hat{N}_{\text{Spon}} \rangle = G^2 \sum_{mn} \lambda_{mn}, \tag{S12}$$

$$\langle \hat{N}_{\text{Stim}} \rangle := G^2 \langle \hat{N}_{\text{seed}} \rangle \sum_{mn} |\tilde{\alpha}_{mn}|^2 \lambda_{mn}. \tag{S13}$$

Equation S13 now explicitly contains the global gain factor $G$. As discussed in the main text, normalizing by the sum over all measurements allows us to eliminate experimentally inaccessible prefactors, including unavoidable optical losses, detector inefficiencies, and, in the present case, the absolute values of $\langle \hat{N}_{\text{seed}} \rangle$ and $G$.

Similarly, Eq.S14 can be rewritten as:

$$Q_{\text{tot}} = \frac{G^2 \sum_{mn} \left( 2 \langle \hat{N}_{\text{seed}} \rangle |\tilde{\alpha}_{mn}|^2 + 1 \right) \lambda_{mn}^2}{\sum_{mn} \left( \langle \hat{N}_{\text{seed}} \rangle |\tilde{\alpha}_{mn}|^2 + 1 \right) \lambda_{mn}}. \tag{S14}$$

Since the explicit value of $G$ is unknown, only the normalized quantity $Q_{\text{tot}}/G^2$ can be experimentally estimated.

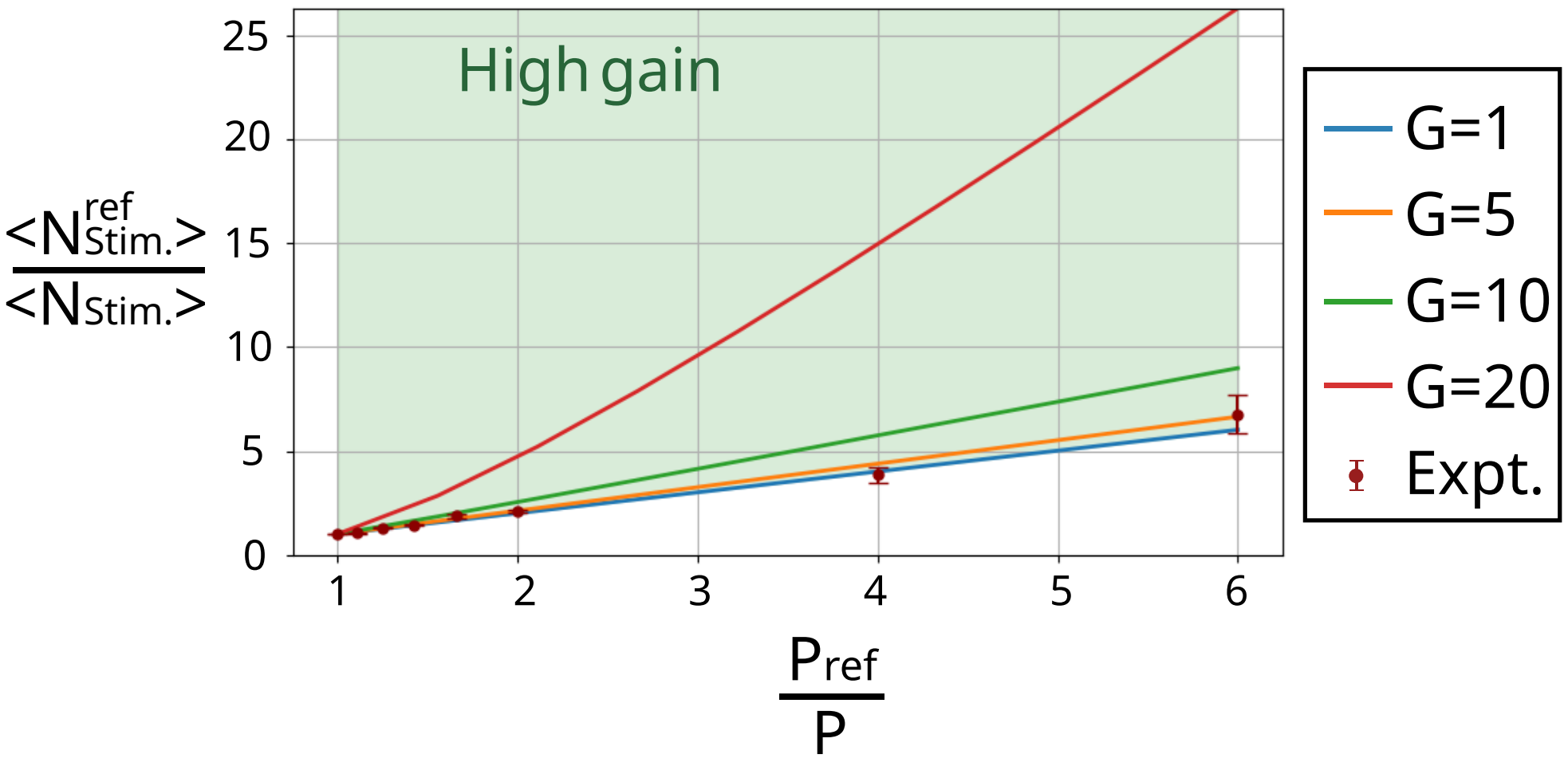

**Fig. S1.** Estimation of the gain regime using StimPDC. To determine the operating gain regime of the experiment, the pump power is progressively reduced from a reference value. If the system initially operates in the high-gain regime, the transition toward the low-gain regime produces a nonlinear scaling or a deviation from unit slope in the normalized stimulated emission. In contrast, the experimental results exhibit a linear dependence with unit slope, consistent with operation entirely within the low-gain regime.

## REFERENCES

1. B. R. Mollow and R. J. Glauber, “Quantum theory of parametric amplification. i,” Phys. Rev. **160**, 1076–1096 (1967).
2. B. R. Mollow and R. J. Glauber, “Quantum theory of parametric amplification. ii,” Phys. Rev. **160**, 1097–1108 (1967).